\documentclass[]{pasj02} 
\usepackage[switch,mathlines]{lineno} 
\usepackage{caption}
\usepackage{natbib,ulem,bm} 

\def\Mdot{\ensuremath{\mathrm{M}_\odot\rm \, yr^{-1}}}
\def\Msun{\ensuremath{\mathrm{M}_\odot}}
\def\Rsun{\ensuremath{\mathrm{R}_\odot}}
\def\Lsun{\ensuremath{\mathrm{L}_\odot}}

\jyear{2026}
\Received{}
\Accepted{}

\begin{document} 

\title{Are Gaia Dormant Black Holes Really Dormant?}

\author{Tatsuya \textsc{Matsumoto}\altaffilmark{1}\altemailmark\orcid{0000-0002-9350-6793} \email{matsumoto@astron.s.u-tokyo.ac.jp} 
}
\altaffiltext{1}{Department of Astronomy, School of Science, The University of Tokyo, Bunkyo-ku, Tokyo 113-0033, Japan}
\author{Ataru \textsc{Tanikawa}\altaffilmark{2}\orcid{0000-0002-8461-5517}
}
\altaffiltext{2}{Center for Information Science, Fukui Prefectural University, 4-1-1 MatsuokaKenjojima, Eiheiji-cho, Fukui 910-1195, Japan}


\KeyWords{xxxx: xxxx --- ......}  

\maketitle

\begin{abstract}
The Gaia Collaboration has recently reported the discovery of 23 new black hole (BH) binaries through astrometric observations. Owing to their large orbital separations, these BHs lack the substantial mass accretion seen in X-ray binaries and are thus considered ``dormant.'' Nevertheless, accretion from the ambient interstellar medium (ISM) or stellar winds from their companions may power faint electromagnetic emission. Using the positions and velocities measured by Gaia, we estimate the mass accretion rates onto these BHs and predict their X-ray and radio fluxes. We find that stellar wind accretion dominates in most systems, although the resulting emission is generally too faint to be detected. For Gaia BH10, our predicted X-ray flux falls short of that of its candidate X-ray counterpart by about six orders of magnitude. This casts doubt on the association or suggests another emission mechanism, although a substantially higher local ISM density cannot be ruled out. In contrast, Gaia BH15 may produce detectable emission powered by accretion of the strong stellar wind from its giant companion. Future X-ray and radio observations of these systems, whether yielding detections or stringent upper limits, will help advance our understanding of accretion onto dormant BHs. 
\end{abstract}


\section{Introduction}
\label{sec:introduction}
The Gaia Collaboration recently reported the discovery of 23 new black hole (BH) binaries in its fourth data release (DR4), based on approximately five years of observations \citep{Gaia+2026_summary,Gaia+2026_BH}. Owing to their large orbital separations, these BHs lack the substantial mass accretion seen in X-ray binaries \citep{Remillard&McClintock2006} and are thus considered ``dormant.'' Such binaries were predicted over half a century ago
\citep{Zeldovich&Guseynov1965,Trimble&Thorne1969},
and Gaia was expected to discover many of them
\citep{Breivik+2017,Mashian&Loeb2017,Yamaguchi+2018,Yalinewich+2018b,Shao&Li2019,Shikauchi+2020}. Indeed, Gaia DR3 led to the discovery of three dormant BHs \citep[Gaia BH1--3;][]{Chakrabarti+2023,ElBadry+2023,ElBadry+2023b,Tanikawa+2023,Gaia+2024_BH3}. Independent searches for dormant BHs in Gaia DR4 are also underway \citep{ElBadry2026,Janssens+2026,Janssens+2026b}. Further analyses will enlarge the sample of dormant BHs, improving our understanding of the Galactic BH population.

However, Gaia BHs may still accrete matter. For instance, accretion from their companions' stellar winds may produce detectable X-rays \citep{ElBadry+2023b,Rodriguez+2024}. They may also accrete from the ambient interstellar medium (ISM), as expected for isolated BHs in our Galaxy \citep{Fujita+1998,Agol&Kamionkowski2002}. Previous estimates of the detectability of ISM-accreting isolated BHs suffer from large uncertainties in their locations and velocities,\footnote{A notable exception is the isolated BH discovered through gravitational microlensing \citep{Sahu+2022,Kimura+2025b}.} in addition to those in accretion and emission physics \citep{Fender+2013,Ioka+2017,Matsumoto+2018,Tsuna+2018,Tsuna&Kawanaka2019,Kimura+2021b}. In contrast, Gaia's astrometric measurements allow us to better constrain the accretion rates onto dormant BHs from both stellar winds and the ISM. 

Interestingly, a possible X-ray counterpart to Gaia BH10 has been reported \citep{Gaia+2026_BH}. If the association is genuine, whether the emission is powered by ISM or stellar wind accretion is an important question. Motivated by this, we investigate the detectability of electromagnetic emission from the 26 dormant BHs reported by the Gaia Collaboration and one additional system reported by \citet{ElBadry2026}.

\section{Bondi Accretion Rate on Gaia-BH}
\label{sec:accretion}

We model mass accretion onto Gaia BHs using the
Bondi--Hoyle--Lyttleton formalism \citep{Hoyle&Lyttleton1939,Bondi&Hoyle1944,Bondi1952}. For an object of mass $M$ moving at a velocity $v$ relative to an ambient medium of density $\rho$ and sound speed $c_{\rm s}$, the Bondi radius is given by
\begin{align}
R_{\rm B}&\simeq\frac{GM}{\widetilde{V}^{2}}
\simeq1.3\times10^{15}{\,\rm cm\,}
\left(\frac{M}{10\,\Msun}\right)
\left(\frac{\widetilde{V}}{10\,\rm km\,s^{-1}}\right)^{-2}\ ,
    \label{eq:R Bondi}
\end{align}
where $G$ and $\widetilde{V}=\sqrt{v^{2}+c_{\rm s}^{2}}$ are the gravitational constant and the effective velocity, respectively. The Bondi accretion rate is then given by
\begin{align}
\dot{M}_{\rm B}&\simeq4\pi \rho R_{\rm B}^{2}\widetilde{V}
    \label{eq:Mdot Bondi}\\
&\simeq5.2\times10^{13}{\,\rm g\,s^{-1}\,}
\left(\frac{M}{10\,\Msun}\right)^{2}
\left(\frac{\widetilde{V}}{10\,\rm km\,s^{-1}}\right)^{-3}
\left(\frac{n_{\rm H}}{1\,\rm cm^{-3}}\right) \,,
    \nonumber
\end{align}
where $\rho=1.4m_{\rm p}n_{\rm H}$ for solar abundances, with $m_{\rm p}$ and $n_{\rm H}$ being the proton mass and hydrogen number density, respectively.

A characteristic accretion rate is the Eddington rate,
\begin{align}
\dot{M}_{\rm Edd}=\frac{L_{\rm Edd}}{\eta c^2}=\frac{4\pi GM}{\eta \kappa_{\rm T}c}\simeq1.4\times10^{19}{\,\rm g\,s^{-1}\,}
\left(\frac{M}{10\,\Msun}\right) \,,
    \label{eq:Mdot Edd}
\end{align}
where $L_{\rm Edd}$, $\eta=0.1$, $c$, and $\kappa_{\rm T}=0.4\,\rm cm^{2}\,g^{-1}$ are the Eddington luminosity, fiducial radiative efficiency, the speed of light, and the Thomson opacity, respectively. The normalized Bondi accretion rate is thus
\begin{align}
\dot{m}_{\rm B}&=\frac{\dot{M}_{\rm B}}{\dot{M}_{\rm Edd}}
    \\
&\simeq3.7\times10^{-6}
\left(\frac{M}{10\,\Msun}\right)
\left(\frac{\widetilde{V}}{10\,\rm km\,s^{-1}}\right)^{-3}
\left(\frac{n_{\rm H}}{1\,\rm cm^{-3}}\right) \ . 
    \nonumber
\end{align}

Gaia astrometry, combined with dust maps, allows us to constrain $v$ and $n_{\rm H}$ in the above equations and hence obtain more reliable estimates of $\dot{M}_{\rm B}$. As discussed in Section~\ref{sec:introduction}, there are two potential accretion channels: accretion from the ambient ISM and from the companions' stellar winds. Below, we estimate $v$ and $n_{\rm H}$ for each channel separately.

\subsection{ISM}
\label{sec:ISM}
Since the local ISM velocity is generally unknown, we assume that the ISM follows Galactic rotation and approximate $v$ by the peculiar velocity of the binary, $v_\bullet$. To estimate $v_\bullet$, we adopt a flat Galactic rotation curve and correct the observed transverse and line-of-sight velocities, $v_{\rm obs,\perp}$ and $v_{\rm obs,/\!/}$, for Galactic rotation and the peculiar motion of the Sun. Let ${\bm V}_{i}$, ${\bm V}_{{\rm Gal,}i}$, and ${\bm v}_{i}$ be the velocities in the Galactic rest frame, the local Galactic rotation velocities, and the peculiar velocities, respectively, with $i=\odot$ for the solar system and $i=\bullet$ for a Gaia BH binary. We then have ${\bm V}_{i}={\bm V}_{{\rm Gal,}i}+{\bm v}_{i}$ and ${\bm v}_{\rm obs}={\bm V}_{\bullet}-{\bm V}_{\odot}$.

\begin{figure}
    \centering
    \includegraphics[width=85mm,bb=0 0 295 248]{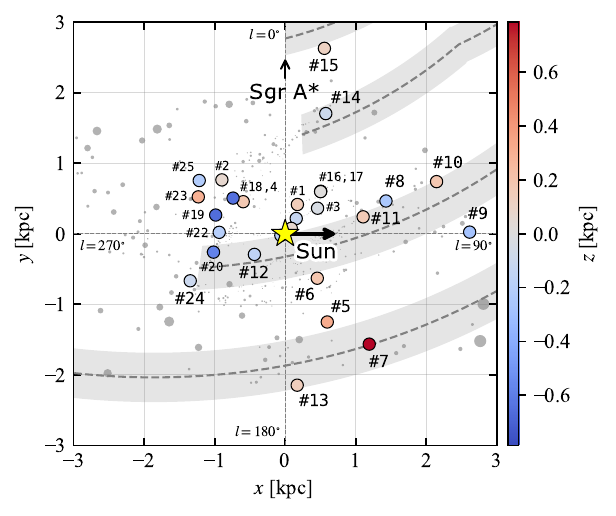}
    \caption{Spatial distribution of Gaia BHs projected onto the Galactic plane. The Sun is at the origin and the Galactic center lies along the positive $y$-axis. The thick black arrow indicates the direction of Galactic rotation at the Sun. Colors indicate heights relative to the Galactic plane. Gray circles and shaded regions represent molecular clouds and spiral arms, respectively \citep{Chen+2020BQ,Reid+2019}.}
    \label{fig:map}
\end{figure}

We adopt a Cartesian coordinate system centered on the Sun, with the $x$-, $y$-, and $z$-axes pointing in the direction of Galactic rotation, toward the Galactic center, and toward the north Galactic pole, respectively (see Fig.~\ref{fig:map}). The solar velocities are then given by 
\begin{align}
{\bm V}_{\rm Gal,\odot}&=V_{\rm rot}(1,0,0)\ ,\\
{\bm v}_{\odot}&=(12.24\,,11.1\,,7.25)\,\rm km\,s^{-1}\ ,
    \label{eq:v sun}
\end{align}
where $V_{\rm rot}=230\,\rm km\,s^{-1}$ \citep{Eilers+2019} and the solar peculiar velocity is taken from \citet{Schonrich+2010}. The position of a Gaia BH binary at Galactic coordinates $(l,b)$ and a distance $d$ from the solar system is expressed as 
\begin{align}
(x,y,z)=d(\cos b\sin l,\cos b\cos l,\sin b)\ ,
\end{align}
and its cylindrical Galactocentric radius is given by $r_\bullet=\sqrt{x^{2}+(r_{\odot}-y)^{2}}$, where $r_{\odot}=8.2\,\rm kpc$ is the distance of the solar system from the Galactic center \citep{GRAVITY+2019_SgrA_distance}. The Galactic rotation velocity at the position of the binary is then given by
\begin{align}
{\bm V}_{\rm Gal,\bullet}
&=V_{\rm rot}\left(\frac{r_{\odot}-y}{r_\bullet},\frac{x}{r_\bullet},0\right)\ .
    \label{eq:V gal bh}
\end{align}

Combining the above relations, we obtain the peculiar velocity of the BH binary as
\begin{align}
{\bm v}_{\bullet}
={\bm v}_{\rm obs}+{\bm V}_{\odot}-{\bm V}_{\rm Gal,\bullet}\ .
    \label{eq:v rel}
\end{align}
We evaluate each velocity component by projecting the velocity vectors onto the Galactic longitude, latitude, and line-of-sight directions. For systems without spectroscopic measurements of the line-of-sight velocity, we assume an isotropic velocity distribution and estimate $v_{\bullet,/\!/}^{2}=(v_{\bullet,b}^{2}+v_{\bullet,l}^{2})/2$. The resulting peculiar velocities are listed in Table~\ref{table:bh parameter}.

We estimate the local ISM densities around the BH binaries using three-dimensional Galactic dust extinction maps \citep{Edenhofer+2024,Dharmawardena+2024}. These maps provide the cumulative extinction along the line of sight. Assuming a constant dust-to-gas ratio and dust opacity, we estimate the local hydrogen number density from the derivative of the $V$-band extinction $A_{V}$ with respect to the line-of-sight distance $D$,
\begin{align}
n_{\rm H}=\frac{N_{\rm H}}{A_{V}}\frac{dA_{V}}{dD}\ ,
\end{align}
where $N_{\rm H}$ is the hydrogen column density. We adopt $N_{\rm H}/A_{V}=1.87\times10^{21}\,\rm cm^{-2}\,mag^{-1}$ \citep{Draine2011}. The extinction map of \citet{Edenhofer+2024} covers distances up to 1250 pc with a radial resolution on parsec scales. They employ the extinction quantity $E=A_{V}/2.8$ \citep{Zhang+2023}. An extended version of their map covering distances up to 2000 pc is also available. The map of \citet{Dharmawardena+2024} extends to 2800 pc with a radial resolution of 1.7 pc.

Table~\ref{table:bh parameter} summarizes the hydrogen number densities estimated using the different extinction maps. The inferred densities can differ by about an order of magnitude, presumably reflecting differences in their reconstruction methods. Since the spatial resolutions of the maps are much larger than the Bondi radii, the inferred densities should be regarded as indicative values rather than strict constraints on the local densities. Nevertheless, such source-specific density estimates are made possible by the precise localization of the BH binaries with Gaia and provide a more realistic basis for estimating accretion rates.

\begin{table*}
\centering
\caption{Parameters of Gaia BHs. From left to right, the columns list the Gaia BH ID, the companion stellar type, the peculiar velocity, the local ISM density, the Bondi accretion rates from the ISM and stellar wind normalized by the Eddington accretion rate, and the X-ray luminosities without and with accretion  suppression, respectively. Boldface indicates the adopted accretion rate used to calculate the X-ray luminosities.}
\label{table:bh parameter}
\begin{tabular}{lcrrrlllcccc}
\hline
Name& Type & $v_{\bullet,\perp}$ & $v_{\bullet,/\!/}$ & $v_{\bullet}$ & $n_{\rm H,E125}^\dagger$ & $n_{\rm H,E200}^\dagger$ & $n_{\rm H,D}^\dagger$& $\dot{m}_{\rm B,ISM}$ & $\dot{m}_{\rm B,wind}$ & $L_{\rm X}$ & $L_{\rm X,sup}$ \\
&&[$\rm km\,s^{-1}$]&[$\rm km\,s^{-1}$]&[$\rm km\,s^{-1}$]&[$\rm cm^{-3}$]&[$\rm cm^{-3}$]&[$\rm cm^{-3}$]&&&[$\rm erg\,s^{-1}$]&[$\rm erg\,s^{-1}$]\\
\hline
BH1 & G & 50.8 & 59.2 & 78.0 & 0.021 & 0.018 & 0.71 & 5.8e-09 & \textbf{2.6e-10} & 5.3e+24 & 2.0e+23 \\
BH2 & RG & 24.0 & 10.5 & 26.2 & 0.46 & 0.18 & 0.16 & 8.5e-08 & \textbf{4.4e-07} & 1.1e+30 & 2.6e+27 \\
BH3 & RG & 426.5 & -349.0 & 551.0 & 2.2 & 2.5 & 0.29 & 1.8e-10 & \textbf{1.7e-07} & 8.4e+29 & 1.2e+27 \\
BH4 & G & 15.7 & 3.4 & 16.1 & 0.11 & 0.085 & 0.069 & 6.9e-08 & \textbf{1.8e-08} & 6.1e+27 & 1.3e+25 \\
BH5 & G & 36.6 & -- & (44.8) & -- & 0.057 & 0.025 & 3.1e-09 & \textbf{2.1e-10} & 5.3e+24 & 1.7e+23 \\
BH6 & sdB & 61.7 & 28.4 & 67.9 & 0.052 & 0.041 & 0.064 & \textbf{7.9e-10} & 7.2e-12 & 3.7e+25 & 3.4e+23 \\
BH7 & F & 31.4 & -- & (38.5) & -- & -- & 0.017 & 1.7e-09 & \textbf{7.6e-12} & 2.5e+22 & 1.1e+22 \\
BH8 & F & 7.0 & -29.0 & 29.9 & -- & 0.26 & 0.070 & 4.2e-08 & \textbf{1.5e-11} & 6.1e+22 & 1.9e+22 \\
BH9 & F & 98.0 & -- & (120.1) & -- & -- & 0.037 & 9.6e-11 & \textbf{5.3e-11} & 4.5e+23 & 5.3e+22 \\
BH10 & sdB & 54.6 & -- & (66.9) & -- & -- & 0.096 & \textbf{1.1e-09} & 4.8e-12 & 6.0e+25 & 5.5e+23 \\
BH11 & G & 21.2 & -0.0 & 21.2 & 0.18 & 0.12 & 0.039 & 5.2e-08 & \textbf{7.4e-10} & 2.7e+25 & 5.1e+23 \\
BH12 & F & 48.0 & -29.8 & 56.5 & 0.029 & 0.024 & 0.099 & 2.3e-09 & \textbf{1.3e-11} & 4.0e+22 & 1.6e+22 \\
BH13 & F & 26.6 & -- & (32.6) & -- & -- & 0.16 & 1.4e-08 & \textbf{8.7e-12} & 1.4e+22 & 1.1e+22 \\
BH14 & A & 13.9 & -- & (17.0) & -- & 0.40 & 0.14 & \textbf{2.7e-07} & 4.3e-10 & 5.7e+29 & 1.2e+26 \\
BH15 & RG & 250.2 & -88.6 & 265.4 & -- & -- & 0.20 & 1.5e-10 & \textbf{1.0e-03} & 1.7e+35 & 1.4e+32 \\
BH16 & G & 85.9 & 74.1 & 113.4 & 0.43 & 0.37 & 0.018 & 1.0e-09 & \textbf{8.1e-10} & 3.0e+25 & 5.6e+23 \\
BH17 & A & 11.3 & 45.2 & 46.6 & 1.4 & 1.5 & 0.49 & \textbf{6.4e-08} & 4.4e-08 & 4.1e+28 & 1.0e+26 \\
BH18 & G & 57.0 & -1.4 & 57.0 & 0.0079 & 0.011 & 0.013 & 4.7e-10 & \textbf{5.9e-12} & 2.1e+22 & 9.2e+21 \\
BH19 & G & 28.2 & -- & (34.6) & 0.0032 & 0.0074 & 0.018 & 1.3e-09 & \textbf{1.9e-11} & 5.8e+22 & 2.0e+22 \\
BH20 & F & 23.3 & -- & (28.5) & 0.022 & 0.026 & 0.014 & 3.2e-09 & \textbf{6.5e-11} & 4.8e+23 & 5.6e+22 \\
BH21 & WD & 40.6 & -- & (49.8) & 0.049 & 0.037 & 0.022 & \textbf{1.5e-09} & -- & 1.2e+26 & 4.6e+23 \\
BH22 & G & 13.5 & 26.8 & 30.1 & 0.072 & 0.044 & 0.031 & 1.2e-08 & \textbf{1.8e-09} & 1.7e+26 & 1.3e+24 \\
BH23 & G & 92.7 & -- & (113.6) & -- & 0.040 & 0.044 & 1.0e-10 & \textbf{1.4e-10} & 1.7e+24 & 1.2e+23 \\
BH24 & G & 40.8 & -- & (50.0) & -- & 0.49 & 0.16 & 1.5e-08 & \textbf{6.3e-11} & 5.4e+23 & 5.9e+22 \\
BH25 & G & 17.6 & 30.5 & 35.2 & -- & 0.0095 & 0.026 & 1.8e-09 & \textbf{1.3e-11} & 3.1e+22 & 1.5e+22 \\
BH26 & G & 54.0 & 50.0 & 73.6 & 0.018 & 0.017 & 0.17 & 1.5e-09 & \textbf{9.3e-12} & 2.0e+22 & 1.1e+22 \\
BH27 & WD & 29.8 & -- & (36.5) & 0.12 & 0.44 & 0.100 & \textbf{3.4e-08} & -- & 1.6e+28 & 2.6e+25 \\
\hline
\multicolumn{12}{l}{$^\dagger$ $n_{\rm H,E125}$, $n_{\rm H,E200}$, and $n_{\rm H,D}$ are estimated from the extinction maps of \citet{Edenhofer+2024} (1.25 and 2 kpc) and}\\
\multicolumn{12}{l}{
\citet{Dharmawardena+2024}, respectively.}\\
\end{tabular}
\end{table*}

\subsection{Stellar Wind}
The stellar wind density at the position of the BH is given by
\begin{align}
\rho=\frac{\dot{M}_{\rm w}}{4\pi r^{2}v_{\rm w}}\, ,
    \label{eq:rho w}
\end{align}
where $\dot{M}_{\rm w}$, $r$, and $v_{\rm w}$ are the companion's mass-loss rate, the binary separation, and the wind velocity, respectively. We adopt the semimajor axis $a$ as a representative separation, although $r$ varies over the orbit in eccentric binaries (see below). As shown in Table~\ref{table:bh parameter}, most Gaia BH companions are considered to be main-sequence stars of spectral types A, F, G, and K. The sample also includes hot subdwarf B (sdB) stars, white dwarfs (WDs), and red giants (RGs). Below, we estimate $\dot{M}_{\rm w}$ and $v_{\rm w}$ for each stellar type.

The mass-loss rates of F-, G-, and K-type stars are observationally estimated to be $\dot{M}_{\rm w}\sim10^{-15}-10^{-13}\Mdot$ \citep{Wood2004}. Here, we adopt the solar value of $2\times10^{-14}\,\Mdot$ \citep{Feldman+1977}. We adopt a wind velocity comparable to the stellar escape velocity,
\begin{align}
v_{\rm w}&\sim\sqrt{\frac{GM_{\star}}{R_{\star}}}
\simeq440{\,\rm km\,s^{-1}\,}
\left(\frac{M_{\star}}{\Msun}\right)^{1/2}
\left(\frac{R_{\star}}{R_{\odot}}\right)^{-1/2}\ ,
    \label{eq:v w}
\end{align}
where $M_\star$ and $R_\star$ are the companion's mass and radius. The latter is estimated using the main-sequence mass--radius relation, $R_{\star}/R_{\odot}=(M_{\star}/\Msun)^{0.8}$ \citep{Kippenhahn+2012}. In contrast, the mass-loss rates of A-type stars are poorly constrained, with observational upper limits of $\dot{M}_{\rm w}\lesssim10^{-10}\Mdot$ \citep{Brown+1990,Lanz&Catala1992}, although some observations suggest $\dot{M}_{\rm w}\sim10^{-13}-10^{-12}\Mdot$ \citep{Bertin+1995}. Theoretically, neither line driving nor coronal heating is expected to efficiently drive winds in A-type stars owing to their relatively low temperatures and weak magnetic activity, respectively \citep{Vick+2010}. Here, we adopt $\dot{M}_{\rm w}=10^{-12}\Mdot$ as an upper limit and allow for lower mass-loss rates. The wind velocity is estimated in the same way as for F-, G-, and K-type stars.

Stellar winds from sdB stars and WDs are expected to be weak owing to their relatively low luminosities and high surface gravities \citep{Unglaub2008,Heber2016}. Observations place upper limits on the mass-loss rates of sdB stars of $\dot{M}_{\rm w}\lesssim10^{-13}\Mdot$ \citep{Mereghetti+2014}, and theoretical studies also suggest inefficient line driving \citep{Krticka+2016}. We adopt $\dot{M}_{\rm w}=10^{-13}\Mdot$ as an upper limit and $v_{\rm w}\simeq700\,\rm km\,s^{-1}$, estimated using Eq.~\eqref{eq:v w} with typical stellar parameters of $R_{\star}=0.2\,R_{\odot}$ and $M_{\star}=0.5\,\Msun$ \citep{Heber2016}. For WDs, we neglect stellar winds.

RGs are expected to have substantial stellar winds. Following \citet{ElBadry+2023b} for Gaia BH2, we adopt the empirical mass-loss relation \citep{Reimers1975}:
\begin{align}
\dot{M}_{\rm w}&\simeq4\times10^{-13}
{\Msun\,\rm yr^{-1}}\,\beta_{\rm R}
\left(\frac{L_{\star}}{L_{\odot}}\right)
\left(\frac{R_{\star}}{R_{\odot}}\right)
\left(\frac{M_{\star}}{\Msun}\right)^{-1}\ ,
\end{align}
where $\beta_{\rm R}=0.1$ is the adopted dimensionless mass-loss parameter and $L_\star$ is the companion's luminosity. The wind velocity is evaluated using Eq.~\eqref{eq:v w}. Table~\ref{table:RG} summarizes the stellar parameters and estimated wind properties.

\begin{table}
\centering
\caption{Parameters of RG companions of Gaia BHs.}
\label{table:RG}
\begin{tabular}{lcccccc}
\hline
Name & $M_{\star}$ & $R_{\star}$ & $L_{\star}$ & $\dot{M}_{\rm w}$ & $v_{\rm w}$ & Ref.\\
& [$\Msun$] & [$\Rsun$] & [$\Lsun$] & [$\Mdot$] & [$\rm km\,s^{-1}$] & \\
\hline
BH2  &1.07&7.77&24.6 &$7\times10^{-12}$&160&(1)\\
BH3  &0.76&4.94&16.1 &$4\times10^{-12}$&170&(2)\\
BH15&0.8  &49   &800$^{a}$&$2\times10^{-9}$&60&(3)\\
\hline
\multicolumn{7}{l}{$^{a}$ Estimated by using the Stefan-Boltzmann's law with}\\
\multicolumn{7}{l}{$T_{\rm eff}=4400\,\rm K$.}\\
\multicolumn{7}{l}{(1) \cite{ElBadry+2023b},}\\
\multicolumn{7}{l}{(2) \cite{Gaia+2024_BH3},}\\
\multicolumn{7}{l}{(3) \cite{Gaia+2026_BH}.}
\end{tabular}
\end{table}

\subsection{Bondi rate}
\label{sec:Bondi rate}

Using the ISM and stellar wind properties estimated above, we calculate the Bondi accretion rates. For ISM accretion, we adopt the total binary mass
$M=M_\bullet+M_\star$ in Eq.~\eqref{eq:Mdot Bondi}
and the effective velocity
\begin{align}
\widetilde{V}=\widetilde{V}_{\rm ISM}
=\sqrt{v_{\bullet}^{2}+c_{\rm s}^{2}}\, ,
\end{align}
with $c_{\rm s}=10\,\rm km\,s^{-1}$. Among the up to three estimates of the ISM density for each binary, we optimistically adopt the largest value to calculate the Bondi rate. Given the larger mass of the BH than that of its companion, we assume that all the ISM material captured by the binary is eventually accreted by the BH. We denote the resulting Bondi rate by $\dot{M}_{\rm B,ISM}$.

For stellar wind accretion, we instead adopt $M=M_{\bullet}$ and
\begin{align}
\widetilde{V}=\widetilde{V}_{\rm wind}
=\sqrt{v_{\rm orb}^{2}+v_{\rm w}^{2}}\, ,
\end{align}
where $v_{\rm orb}=\sqrt{G(M_\bullet+M_\star)/a}$ is the relative orbital velocity for a circular orbit, and we neglect the sound speed of the stellar wind. For eccentric binaries, the binary separation and orbital velocity vary between their pericenter and apocenter values, $r_{\substack{\rm peri\\\rm apo}}=a(1\mp e)$ and $v_{\substack{\rm peri\\\rm apo}}=v_{\rm orb}\sqrt{\frac{1\pm e}{1\mp e}}$, where $e$ is the orbital eccentricity. Comparing the Bondi accretion rates at pericenter and apocenter, we find that the former is higher for all the systems. We therefore optimistically adopt the pericenter value as $\dot{M}_{\rm B,wind}$.

Our estimate of $\dot{M}_{\rm B,wind}$ assumes that the wind properties do not vary significantly across the Bondi radius, i.e., $R_{\rm B}\ll r$. This condition is satisfied for most binaries, but Gaia BH15 has $R_{\rm B}/r\simeq0.5$ owing to its slow stellar wind. An alternative estimate based on the solid angle subtended by the Bondi radius as seen from the companion is $\sim\dot{M}_{\rm w}(R_{\rm B}/r)^{2}$, which is smaller than the Bondi rate by a factor of $\sim v_{\rm w}/\widetilde{V}_{\rm wind}$. Since $v_{\rm w}\sim v_{\rm orb}$ in this binary, the two estimates are comparable.

The Bondi accretion rates normalized by the Eddington accretion rate, $\dot{m}_{\rm B,ISM}$ and $\dot{m}_{\rm B,wind}$, are listed in Table~\ref{table:bh parameter}. Overall, the estimated accretion rates are highly sub-Eddington.

\begin{figure}
    \centering
    \includegraphics[width=85mm,bb=0 0 279 205]{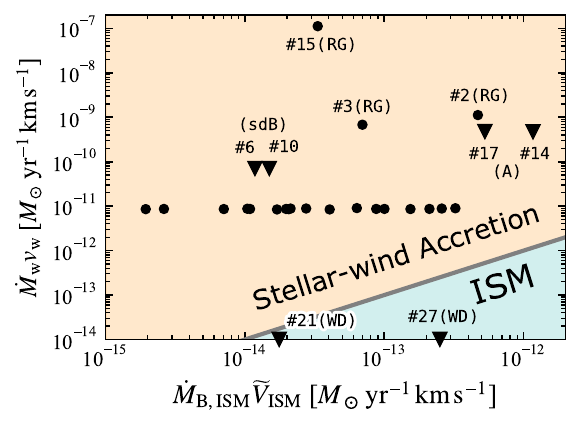}
    \caption{Momentum supply rates of the accreting ISM and stellar winds. Orange (blue) shading indicates dominant stellar wind (ISM) accretion. Downward triangles denote upper limits, and numbers label BHs with non-FGK companions.}
    \label{fig:Pdot}
\end{figure}

So far, we have considered the two accretion channels independently, but in practice, one is expected to dominate. A sufficiently strong stellar wind can prevent ISM accretion, and vice versa. The dominant channel can be identified by comparing the momentum supply rates \citep{Talbot&Newman1977,Tanaka+2017Shuta}. In particular, ISM accretion is expected to dominate when 
\begin{align}
\dot{M}_{\rm B,ISM}\widetilde{V}_{\rm ISM}
\gtrsim\dot{M}_{\rm w}v_{\rm w}\, .
\end{align}
Figure~\ref{fig:Pdot} compares the two momentum supply rates. Except for binaries with WD, sdB, or A-type companions, whose stellar winds are absent or potentially very weak, stellar wind accretion is expected to dominate.

\section{X-ray and Radio Detectability}
\label{sec:detectability}

We first estimate the X-ray emission assuming that all the material captured through Bondi accretion forms an accretion disk and reaches the BH. At highly sub-Eddington accretion rates, the disk is expected to form a radiatively inefficient accretion flow (RIAF) \citep[e.g.,][]{Ichimaru1977,Narayan&Yi1994,Yuan&Narayan2014}. Following previous studies \citep{ElBadry+2023b,Rodriguez+2024}, we adopt the bolometric radiative efficiency \citep{Xie&Yuan2012}: 
\begin{align}
\eta=\frac{L}{\dot{M}c^{2}}
\simeq1.58\,(100\dot{m})^{0.65}\, ,
    \label{eq:eta}
\end{align}
where $\dot{m}\equiv\dot{M}/\dot{M}_{\rm Edd}$, and the efficiency is assumed to remain constant for $\dot{m}>3\times10^{-5}$. The X-ray luminosity is then given by $L_{\rm X}=f_{\rm X}L$. Motivated by \citet{Tsuna+2018}, we adopt $f_{\rm X}=0.1$ as a fiducial value, although it could be as small as $\sim10^{-3}-10^{-2}$ depending on the physical processes in the RIAF \citep[e.g.,][]{Kimura+2021b,Koshimizu&Kimura2026}. 

\begin{figure*}
\begin{center}
\includegraphics[width=165mm,bb=0 0 483 177]{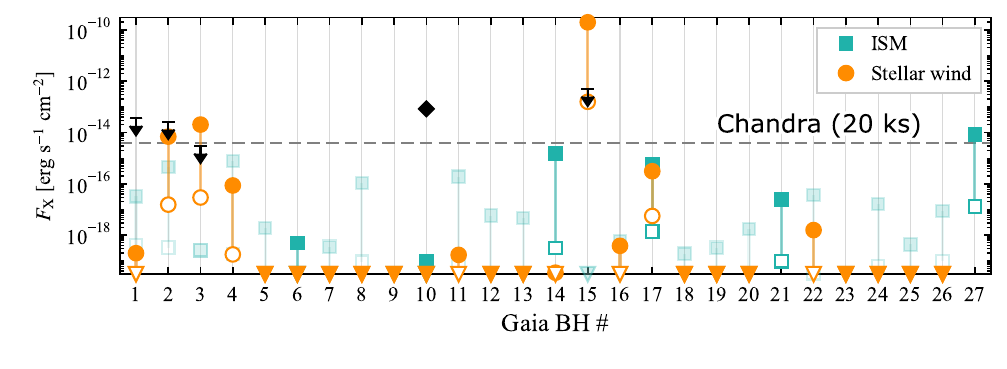}
\includegraphics[width=165mm,bb=0 0 483 177]{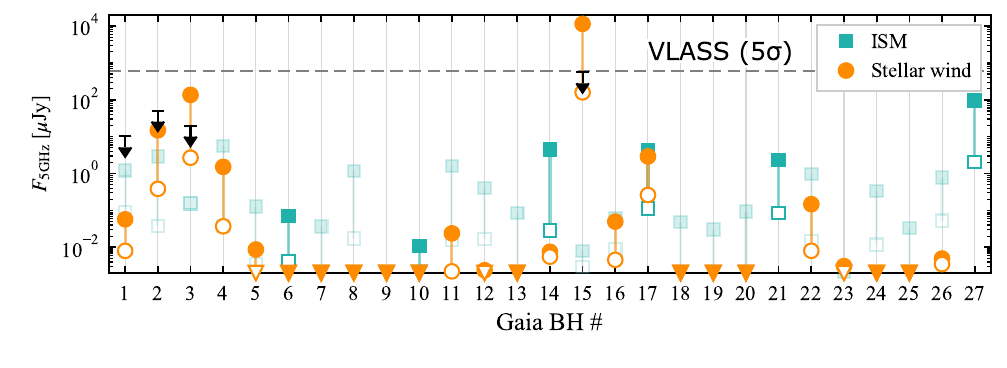}
\caption{
({\bf Top}) Predicted X-ray fluxes of Gaia BHs.
Blue and orange symbols represent emission powered by ISM and stellar wind accretion, respectively. Faded symbols denote accretion channels that are not expected to operate. Filled and open symbols represent predictions without and with accretion suppression by disk winds, respectively. Colored downward triangles indicate predicted fluxes below the plotted range. Black downward arrows and the diamond denote observational upper limits and a candidate X-ray counterpart to Gaia BH10, respectively. The horizontal dashed line indicates the typical Chandra sensitivity for a 20-ks exposure.
({\bf Bottom}) Same as the top panel but for the radio flux density at $5\,{\rm GHz}$. The horizontal dashed line indicates the typical $5\sigma$ sensitivity of VLASS, assuming a flat radio spectrum.}  
\label{fig:flux}
\end{center}
\end{figure*}

The resulting X-ray luminosities and fluxes ($F_{\rm X}=L_{\rm X}/4\pi d^2$) are shown in Table~\ref{table:bh parameter} and in the top panel of Fig.~\ref{fig:flux}, respectively. The predicted X-ray flux exceeds the observational upper limit for Gaia BH3. This discrepancy can be alleviated by accounting for accretion suppression by disk winds \citep{ElBadry+2023b,Rodriguez+2024,Cappelluti+2024}. In RIAFs, strong outflows are expected to prevent a substantial fraction of the captured material from reaching the BH. The accretion rate decreases toward smaller radii as $\dot{M}\propto\widehat{r}^{s}$ \citep{Blandford&Begelman1999}, where $\widehat{r}$ is the radial distance from the BH and $0<s<1$. We adopt a commonly used value of $s=0.5$. The net accretion rate is then estimated as 
\begin{align}
\dot{M}_{\rm net}\simeq\dot{M}_{\rm out}\left(\frac{10R_{\rm S}}{R_{\rm out}}\right)^{s}\ ,
\end{align}
where $\dot{M}_{\rm out}$ is the accretion rate at the outer disk radius $R_{\rm out}$, and $R_{\rm S}=2GM_{\bullet}/c^{2}$ is the Schwarzschild radius. For $R_{\rm out}<10R_{\rm S}$, we assume no accretion suppression.

In previous studies, the disk outer radius was assumed to be comparable to the Bondi radius for stellar wind accretion, $R_{\rm out}\sim GM_{\bullet}/v_{\rm w}^{2}$. Alternatively, we estimate the outer radius as the circularization radius of the captured material. The specific angular momentum $j$ of the material arises from density and velocity fluctuations across  the Bondi radius \citep{Shapiro&Lightman1976}. For simplicity, we consider only density fluctuations and estimate \citep{Agol&Kamionkowski2002}
\begin{align}
j\sim\frac{\delta\rho}{\rho}R_{\rm B}\widetilde{V}\, .
\end{align}
For ISM accretion, we extrapolate the observed density fluctuations, $\delta\rho/\rho\sim(R/6\times10^{18}\,{\rm cm})^{1/3}$ \citep{Armstrong+1995,Draine2011}, down to the Bondi scale. For stellar wind accretion, the radial density profile $\rho\propto r^{-2}$ gives $\delta\rho/\rho\sim R_{\rm B}/r$. Here, we neglect geometric projection effects, which would reduce the angular momentum and hence weaken the accretion suppression. Using these estimates, we obtain the circularization radius as
\begin{align}
R_{\rm out}=\frac{j^{2}}{GM_{\bullet}}\sim\left(\frac{\delta\rho}{\rho}\right)^{2}R_{\rm B}\ ,
\end{align}
which is typically smaller than the Bondi radius. Therefore, previous studies may have overestimated the accretion suppression and obtained overly conservative predictions for the X-ray emission.

The X-ray luminosities and fluxes accounting for accretion suppression are also shown in Table~\ref{table:bh parameter} and in the top panel of Fig.~\ref{fig:flux}, respectively. The luminosities are reduced by a few orders of magnitude, and the resulting fluxes are consistent with the observational upper limits for Gaia BH3 \citep{Cappelluti+2024,Gilfanov+2024,Sbarufatti+2025}.

Among the Gaia BHs, only Gaia BH10 has a possible X-ray counterpart detected by Swift \citep{Evans+2020}, with an X-ray flux of $F_{\rm X}\simeq8\times10^{-14}\,{\rm erg\,s^{-1}\,cm^{-2}}$, which is $\sim10^{6}$ times higher than even our optimistic estimate. Given the limited spatial resolution of the extinction maps and the location of the binary in the Local Arm (Fig.~\ref{fig:map}), where the ISM is rich in structure, the binary may reside in an unresolved region of higher density. However, given the luminosity dependence on the density, $L_{\rm X}\propto n_{\rm H}^{1.65}$, the required density of $n_{\rm H}\sim300\,{\rm cm^{-3}}$ is rather high. This raises the possibility that the association is spurious or that another emission mechanism is at work.

Another interesting system is Gaia BH15, which hosts the most massive BH, $M_{\bullet}\simeq37\,\Msun$, among the Gaia BHs \citep{Gaia+2026_BH}. The strong stellar wind from its RG companion (see Table~\ref{table:RG}) may result in a large X-ray flux. We found no cataloged X-ray source near Gaia BH15. Using HILIGT \citep{Saxton+2022,Konig+2022},\footnote{\texttt{https://xmmuls.esac.esa.int/hiligt/}} we derived a $3\sigma$ upper limit on the X-ray flux of $F_{\rm X}\lesssim5\times10^{-13}\,{\rm erg\,s^{-1}\,cm^{-2}}$ in the 0.2--2 keV band from the ROSAT All-Sky Survey data \citep{Boller+2016} obtained on 1990 September 3 (with an exposure of 290.7 s), assuming a power-law spectrum with a photon index of $\Gamma=2$ and $N_{\rm H}=10^{21}\,{\rm cm^{-2}}$. The latter is the highest value available in HILIGT, but the larger column density of $N_{\rm H}\simeq8\times10^{21}\,{\rm cm^{-2}}$ inferred from the extinction of $A_V=4.2$ would make the upper limit less stringent. In addition, the observation epoch does not coincide with pericenter passage. Despite the moderate orbital eccentricity of $e=0.490\pm0.012$, we find that the accretion rate and X-ray flux differ between pericenter and apocenter by factors of only $\sim2$ and $\sim3$, respectively. Considering these effects, the current upper limit does not strongly constrain our model. Given the previous pericenter passage on 2020 January 20 (MJD 58867, \citealt{Gaia+2026_BinaryProcessing,Gaia+2026_SpectroscopicCharacterisation}) and the orbital period of $2620.7\pm3.5\,\rm days$, the next pericenter passage is expected on 2027 March 24 with an uncertainty of $\simeq30$ days. We encourage deeper X-ray observations around this epoch and subsequent monitoring, since the X-ray emission may peak after pericenter passage owing to the finite free-fall timescale of $\sim50$ days at the Bondi radius. 

Finally, we estimate the radio flux densities using the empirical correlation between the radio and X-ray luminosities and BH mass, known as the fundamental plane of BH activity \citep[e.g.,][]{Merloni+2003}: 
\begin{align}
\log\left(\frac{L_{\rm 5GHz}}{\rm erg\,s^{-1}}\right)=7.33+0.6\log\left(\frac{L_{\rm X}}{\rm erg\,s^{-1}}\right)+0.78\log\left(\frac{M_{\bullet}}{\Msun}\right)\ ,
\end{align}
where $L_{\rm 5GHz}=\nu L_{\nu}$ at $\nu=5\,{\rm GHz}$. Note that this relation was calibrated using the 2--10 keV X-ray luminosity, whereas our estimate of $L_{\rm X}$ does not assume a specific energy band, introducing an additional uncertainty in the predicted radio flux densities. The results are shown in the bottom panel of Fig.~\ref{fig:flux}. For Gaia BH1--3, the predicted radio flux densities are consistent with the observational non-detections \citep{ElBadry+2023b,Rodriguez+2024,Sjouwerman&Blanchard2024}.

For Gaia BH15, we examined the publicly available 3-GHz Quick Look image from Epoch 3.2 of the Very Large Array Sky Survey (VLASS; \citealt{Lacy+2020,Kimball+2026}), retrieved from the Canadian Astronomy Data Centre (CADC).\footnote{\texttt{https://www.cadc.hia.nrc.gc.ca/en/vlass/}} The observation was conducted on 2024 September 27, near apocenter passage. No significant radio emission was found at the position of Gaia BH15. From the local rms noise of $187\,\mu{\rm Jy\,beam^{-1}}$ in the associated rms map, we obtained a $3\sigma$ upper limit on the flux density of $562\,\mu{\rm Jy}$. Assuming a flat radio spectrum and considering the uncertainties in our estimates, including the intrinsic scatter in the fundamental plane relation, our predictions are not necessarily inconsistent with this upper limit. Future, more sensitive radio observations may reveal a radio counterpart to Gaia BH15.

Overall, stellar wind accretion is expected to dominate in most Gaia BH binaries, although the resulting emission is generally too faint to be detected. Gaia BH15 is a particularly promising target for future X-ray and radio observations. Such observations will provide valuable constraints on the physics of accretion onto dormant BHs at extremely low accretion rates.



\begin{ack}
T.M. is grateful to Kenta Hotokezaka, Kohei Inayoshi, and Yudai Suwa for their mild encouragement. T.M. also thanks Teruaki Enoto for for his help checking X-ray catalogs, Shigeo S. Kimura for useful comments on the radiation mechanisms of accreting black holes, and Kanako Narita for assistance in examining the VLASS image. The National Radio Astronomy Observatory is a facility of the National Science Foundation operated under cooperative agreement by Associated Universities, Inc. CIRADA is funded by a grant from the Canada Foundation for Innovation 2017 Innovation Fund (Project 35999), as well as by the Provinces of Ontario, British Columbia, Alberta, Manitoba and Quebec.
\end{ack}

\section*{Funding}
This research is supported by JSPS KAKENHI (grant No. 23H04900, 24K07040, 24K17088, and 25K01035).
 
\section*{Data availability} 
The data underlying this article will be shared on reasonable request to the corresponding author.

\bibliographystyle{aasjournalv7}
\bibliography{reference_matsumoto}

\end{document}